\documentclass[10pt,twocolumn,letterpaper]{article}

\usepackage[pagenumbers]{cvpr} %

\usepackage[dvipsnames]{xcolor}

\newcommand{\TODO}[1]{\textbf{\color{red}[TODO: #1]}}

\newcommand{\egor}[1]{\textcolor{teal}{[Egor: #1]}}
\newcommand{\arya}[1]{\textcolor{orange}{[Arya: #1]}}
\newcommand{\hit}[1]{\textcolor{Orchid}{[Ivan: #1]}}
\newcommand{\ms}[1]{\textcolor{blue}{[Manolis: #1]}}
\newcommand{\mypara}[1]{\vspace{2pt}\noindent\textbf{#1}}

\newcommand{\methodname}{LCQRemesh\xspace}
\newcommand{\ours}{\methodname}
\newcommand{\ourtitle}{\ours: Loop-Constrained Quad Remeshing for Animation\xspace}

\newif\ifshowcomments
\showcommentstrue
\ifshowcomments\else
  \long\renewcommand{\TODO}[1]{}
  \long\renewcommand{\egor}[1]{}
  \long\renewcommand{\arya}[1]{}
  \long\renewcommand{\hit}[1]{}
  \long\renewcommand{\ms}[1]{}

\fi

\usepackage{tabularx}
\usepackage{graphicx}
\usepackage{wrapfig}    %
\usepackage{colortbl}   %
\usepackage{booktabs}
\usepackage{tikz}
\usetikzlibrary{arrows.meta,positioning,calc}  %
\newcolumntype{Y}{>{\centering\arraybackslash}X}

\definecolor{cvprblue}{rgb}{0.21,0.49,0.74}
\usepackage[pagebackref,breaklinks,colorlinks,allcolors=cvprblue]{hyperref}

\def\confName{CVPR}
\def\confYear{2027}

\title{\ourtitle}

\author{
 Egor Fokin \quad \quad Arya Faghihy \quad Hou In Ivan Tam \quad Manolis Savva \\
 Simon Fraser University \\
  {\small{\url{https://3dlg-hcvc.github.io/lcqremesh/}}}
}

\begin{document}
\maketitle
\begin{abstract}
While recent 3D generative models can synthesize detailed shapes in seconds, their outputs are often dense, unstructured triangle meshes that cannot be directly animated.
Converting them into animation-ready quad meshes still requires significant manual effort, particularly to form edge loops: closed rings of edges around deforming regions such as the eyes, mouth, and joints that prevent tearing and distortion during motion.
Classical remeshing methods optimize low-level geometric properties and miss these semantic loops, while recent VLM approaches capture them in image space but struggle to preserve them in the final 3D mesh.
We present \ours, a method that combines classical remeshing and VLMs to produce high-quality quad meshes with artist-like edge loops.
\ours extracts candidate loops from a VLM-lifted 3D direction field and enforces their closure via lightweight linear constraints during parameterization, yielding closed rings of edges in the final mesh.
Evaluated on a curated set of artist-created meshes, \ours reproduces 36.0\% of ground-truth edge loops, 10 percentage points more than the best baseline, while achieving the highest mesh quality and deforming significantly closer to handmade topology under artist-created animation rigs.
\end{abstract}

\section{Introduction}

Modern 3D generative models~\cite{xiang2025trellis,hunyuan3d2025,zhang2024clay} are capable of synthesizing intricate 3D shapes from text or images in seconds, yet their outputs remain largely unusable for downstream tasks such as character animation and motion retargeting.
Much like digital sculpts from artists, these models typically produce dense, unstructured triangle meshes whose edges follow no meaningful layout.
To make such assets usable in production, they must undergo \emph{quad remeshing} (or \emph{retopology}): replacing the unstructured triangulation with a lightweight quad mesh whose edge flow aligns with surface features and anticipated motion.
Done manually, this process takes experienced artists hours per asset, creating a severe bottleneck that negates much of the speed of generative 3D creation.

\begin{figure}[t]
    \centering
    \newcommand{\introcell}[1]{\includegraphics[width=1.525in]{figures/imgs/intro_#1.jpg}}
    \newcommand{\introrow}[1]{\rotatebox{90}{\makebox[0.897in][c]{\scriptsize #1}}}
    \begin{tabular}{@{}c@{\hspace{0.03in}}c@{\hspace{0.03in}}c@{}}
        & {\small \textbf{A}: No loops around the eyes} & {\small \textbf{B}: Loops around the eyes} \\[1pt]
        \introrow{Rest} & \introcell{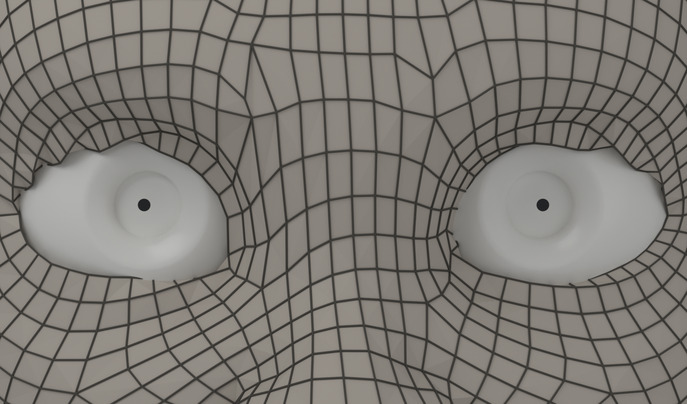} & \introcell{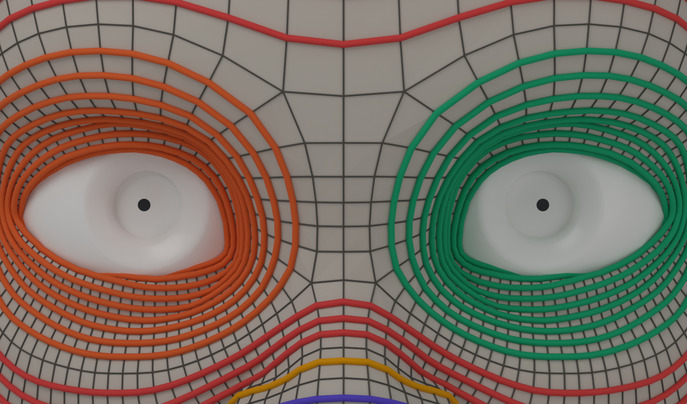} \\[1pt]
        \introrow{Eyes closed} & \introcell{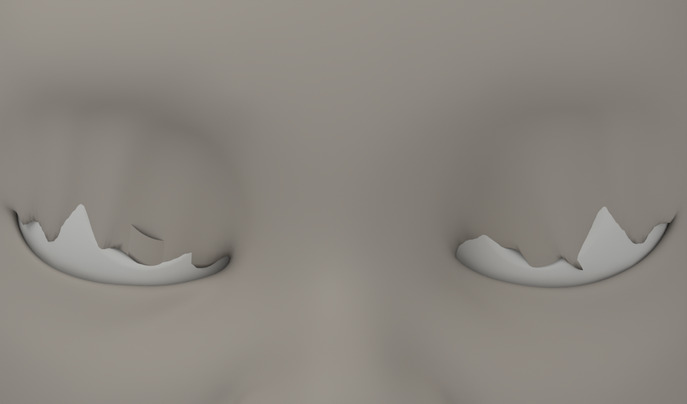} & \introcell{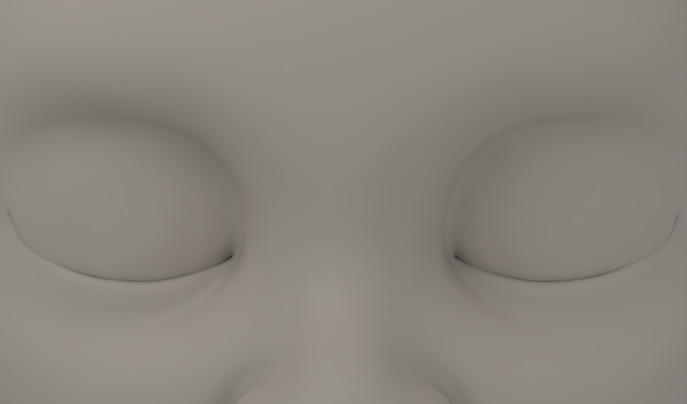} \\
    \end{tabular}
    \vspace{-0.5em}
    \caption{
        \textbf{Edge loops determine the quality of mesh animation.}
        We drive two remeshes of the same input with the artist's face rig.
        \textbf{A}: CrossLift's~\cite{decatur2026look} quad mesh has no edge loops around the eyes, so the eye openings' rims zigzag between the eyelids and the eye sockets. When the eyes close, the lids tear into teeth.
        \textbf{B}: \ours (ours) rings the eyes with closed edge loops (colored), allowing the lids to close smoothly.
    }
    \vspace{-1.2em}
    \label{fig:loop_intro}
\end{figure}

What makes quad remeshing particularly challenging for animation-ready assets is that the topology must not only follow the static surface geometry, but also anticipate how the surface will deform under motion.
Specifically, artists organize topology around deforming regions using \emph{edge loops}: closed, concentric rings of edges that encircle features such as the eyes, mouth, and limb joints.
As shown in \cref{fig:loop_intro}, when the character's eyelids close, a mesh that lacks dedicated edge loops around the eyes suffers from severe jagged tearing, whereas a mesh with proper loops deforms smoothly and cleanly.
The placement of these loops is largely governed by semantic function and cannot be inferred from local geometry alone: a closed eyelid may be nearly flat in a static rest pose, yet still requires these loops to enable downstream animation.

Existing remeshing paradigms struggle to capture these semantic structures.
Classical methods~\cite{bommes2013quad} compute a 3D direction field aligned with surface curvature~\cite{hertzmann2000illustrating,alliez2003anisotropic,ray2008nsymmetry} and map the surface via global parameterization to extract a quad grid~\cite{bommes2009mixed,kalberer2007quadcover}.
However, because they optimize purely geometric objectives, they work well only for static objects and miss semantic loops.
While learning-based approaches~\cite{dielen2021learning,zhang2026learning} attempt to learn topological priors from artist meshes, they are bottlenecked by the scarcity of production-grade topology in large-scale 3D datasets~\cite{deitke2023objaverse,zhang2025texverse}.
To bypass 3D data scarcity, CrossLift~\cite{decatur2026look} recently leveraged the strong 2D priors from vision-language models (VLMs) by lifting VLM-generated multi-view topology drawings into a 3D direction field.
Yet, because a direction field only provides local directional guidance, the loops in these drawings rarely survive into the final mesh: multi-view inconsistencies and approximation errors during parameterization prevent paths around semantic regions from closing into rings.

\begin{figure}[t]
    \centering
    \begin{tabular}{@{}c@{}c@{\hspace{0.07in}}!{\color{black!45}\vrule width 0.5pt}@{\hspace{0.09in}}c@{\hspace{0.08in}}}
        \includegraphics[height=0.9046in]{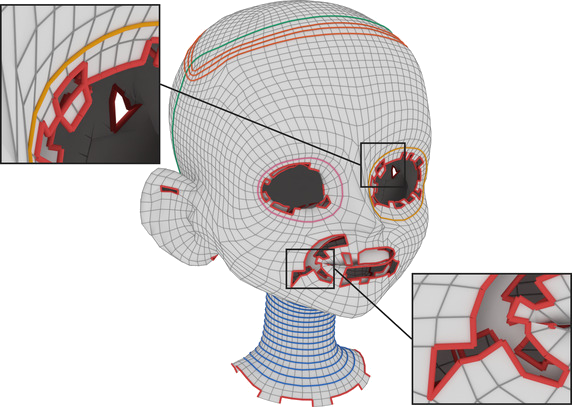} & \hspace{-0.2in}\includegraphics[height=0.9046in]{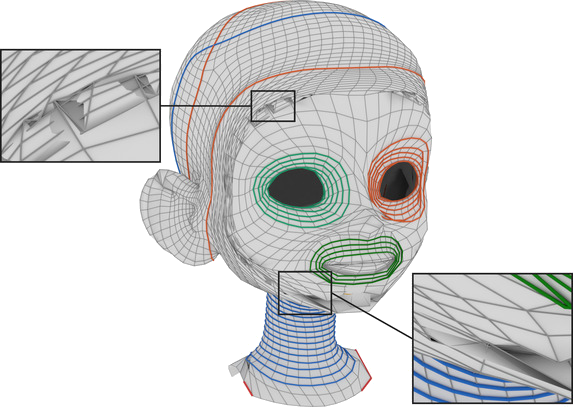} & \includegraphics[height=0.9046in]{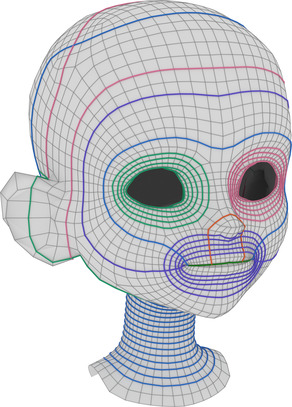} \\
        {\scriptsize MIQ} & {\scriptsize QuadWild}\hspace{0.2in} & {\scriptsize \ours}
    \end{tabular}
    \caption{
        \textbf{Fixing loop positions breaks the mesh.}
        Given the same candidate loops, forcing mesh edges onto their exact paths either fragments the loops and collapses nearby regions into holes (MIQ~\cite{bommes2009mixed}) or creates thin strips with degenerate, overlapping quads (QuadWild~\cite{pietroni2021reliable}).
        \ours (ours) enforces closure without fixing positions, yielding clean edge loops.
    }
    \vspace{-1.2em}
    \label{fig:position_fixing}
\end{figure}

To bridge this gap, we present \ours, a method that enforces edge loops directly during surface parameterization.
Rather than relying on local directional guidance alone, \ours explicitly extracts candidate loops from the lifted 3D direction field, by tracing its lines that close on themselves.
We then group loops that run approximately parallel to each other (offset inward or outward) into a topological family and encode each family as a single linear constraint in the parameterization solver, ensuring that the extracted quad edges close into a continuous ring.
Because our formulation only requires each loop to close on itself without fixing its exact position on the surface, the solver remains free to place loops where they maximize overall mesh quality.

We evaluate \ours on a curated benchmark of 101 artist-created character meshes spanning diverse shapes, including rigged characters for deformation testing.
Our results reproduce 36.0\% of ground-truth artist edge loops, outperforming the best baseline by 10 percentage points, while achieving the highest overall mesh quality.
When posed using artist-created facial rigs across 245 expression controls, our meshes deform significantly closer to handmade topology than all baselines.
We further demonstrate that \ours enables clean, artifact-free facial motion retargeting from monocular video, highlighting the practical benefits of our method for animation pipelines.
In summary:
1) we introduce a lightweight linear constraint formulation that enforces closed edge loops while preserving overall mesh quality; 
2) based on this formulation, we present \ours, an automatic quad remeshing pipeline that leverages VLM predictions to generate meshes with artist-like edge loops; and
3) we curate a benchmark of artist-created meshes for evaluation, showing that \ours produces meshes that are both high-quality and suitable for animation.

\section{Related Work}

\begin{figure*}[t]
    \centering
    \begin{tikzpicture}[x=1in, y=1in, every node/.style={inner sep=0pt, outer sep=0pt}, arrow/.style={-{Latex[length=1.5mm, width=1.3mm]}, line width=0.6pt, draw=black!60}, label/.style={font=\scriptsize, text=black, anchor=north}, stage/.style={font=\footnotesize\bfseries, text=black!80, anchor=base}, note/.style={font=\scriptsize\itshape, text=black!80}]
    \node[anchor=south west] (drawings) at (0.000, 0.000) {\includegraphics[height=1.051in]{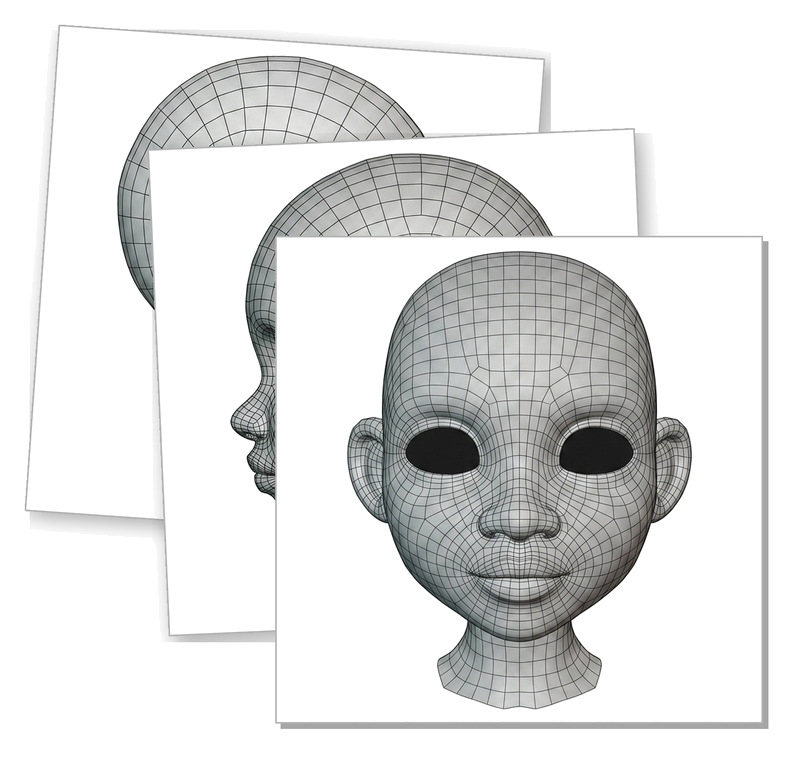}};
    \node[anchor=south west] (field) at (1.245, 0.000) {\includegraphics[height=1.051in]{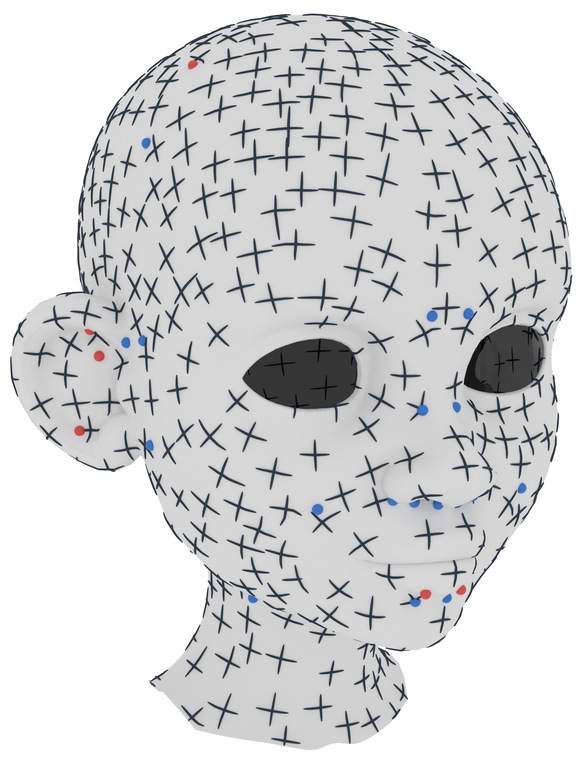}};
    \node[anchor=south west] (traces) at (2.185, 0.000) {\includegraphics[height=1.051in]{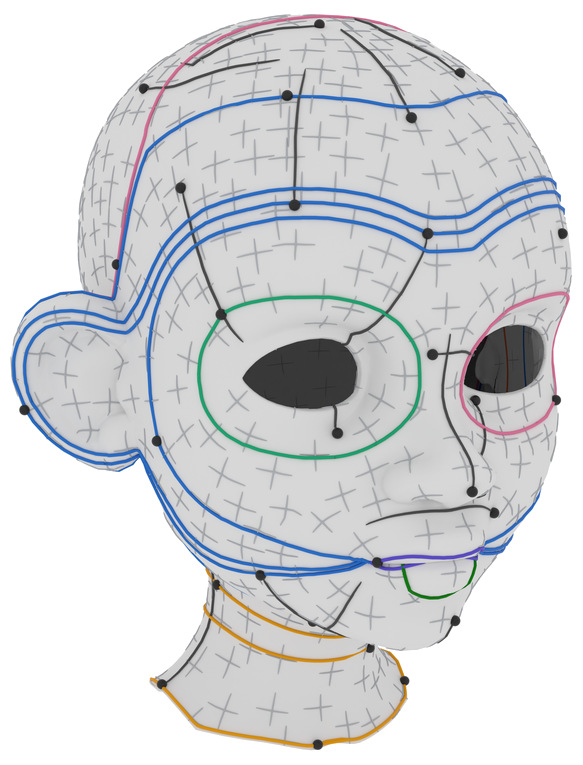}};
    \node[anchor=south west] (classes) at (3.126, 0.000) {\includegraphics[height=1.051in]{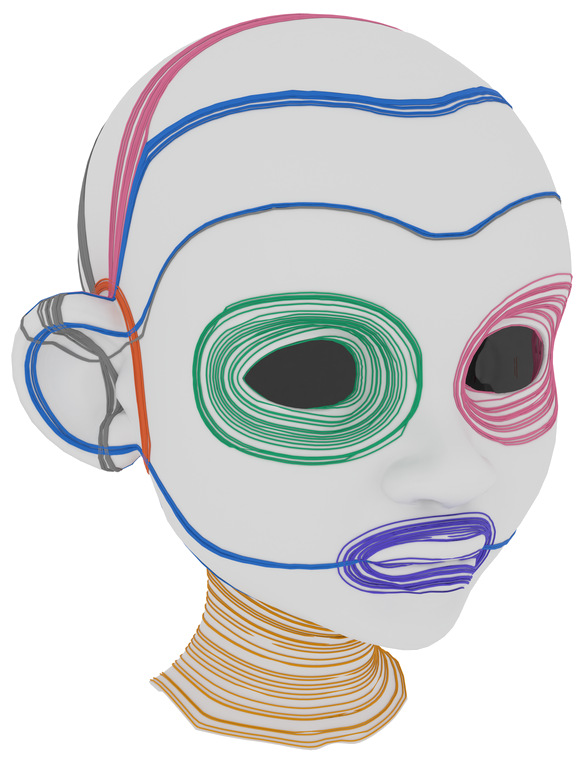}};
    \node[anchor=south west] (merged) at (4.067, 0.000) {\includegraphics[height=1.051in]{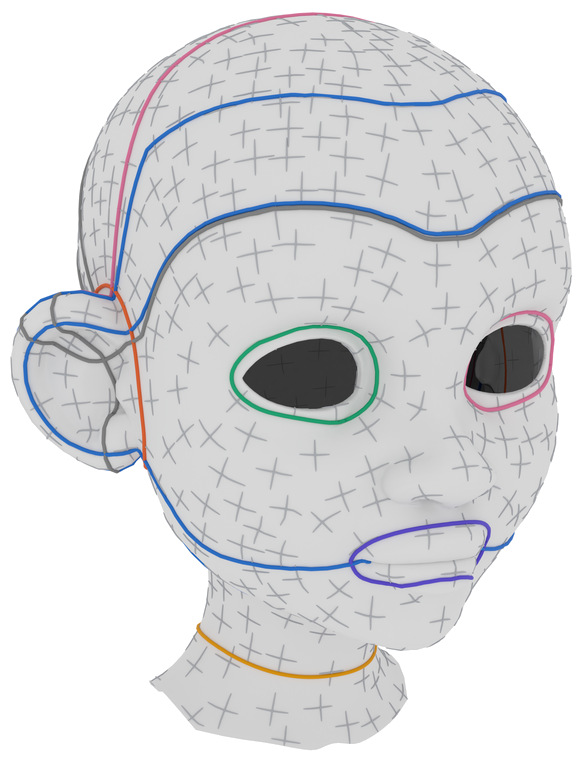}};
    \node[anchor=south west] (domain) at (5.038, 0.000) {\includegraphics[height=1.345in]{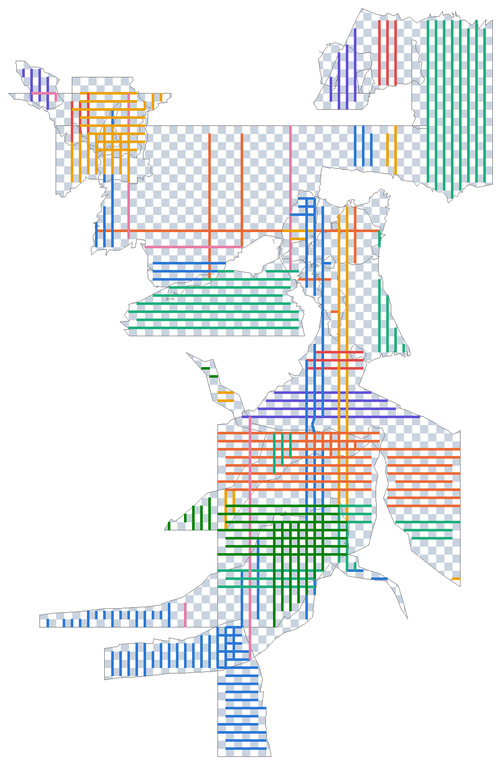}};
    \node[anchor=south west] (mesh) at (6.069, 0.000) {\includegraphics[height=1.051in]{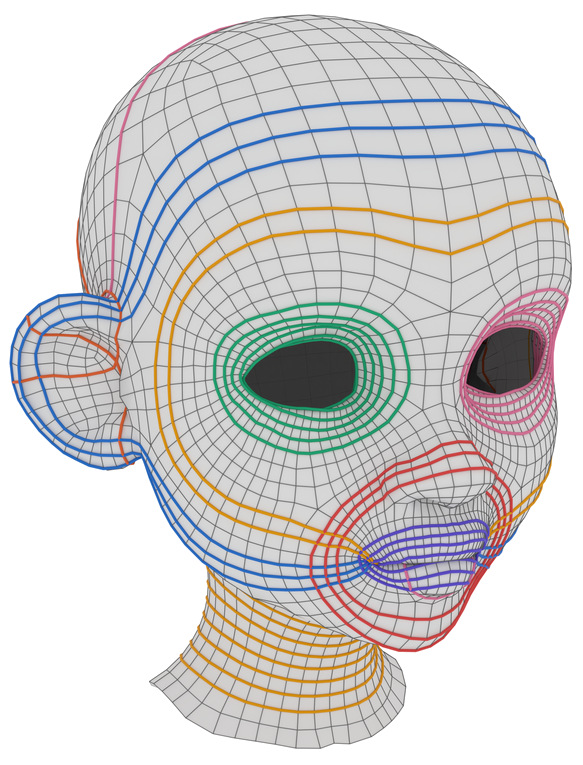}};
    \draw[arrow] ([xshift=1pt]drawings.east |- 0, 0.525) -- ([xshift=-1pt]field.west |- 0, 0.525);
    \draw[arrow] ([xshift=1pt]field.east |- 0, 0.525) -- ([xshift=-1pt]traces.west |- 0, 0.525);
    \draw[arrow] ([xshift=1pt]traces.east |- 0, 0.525) -- ([xshift=-1pt]classes.west |- 0, 0.525);
    \draw[arrow] ([xshift=1pt]classes.east |- 0, 0.525) -- ([xshift=-1pt]merged.west |- 0, 0.525);
    \draw[arrow] ([xshift=1pt]merged.east |- 0, 0.525) -- ([xshift=-1pt]domain.west |- 0, 0.525);
    \draw[arrow] ([xshift=1pt]domain.east |- 0, 0.525) -- ([xshift=-1pt]mesh.west |- 0, 0.525);
    \node[label] at (0.552, -0.045) {(a) VLM drawings};
    \node[label, align=center] at (1.645, -0.045) {(b) Processed\\cross field};
    \node[label] at (2.586, -0.045) {(c) Traced field lines};
    \node[label] at (3.527, -0.045) {(d) Closed, by family};
    \node[label] at (4.468, -0.045) {(e) Loop constraints};
    \node[label, align=center] at (5.479, -0.045) {(f) Parameterization\\in $uv$};
    \node[label] at (6.470, -0.045) {(g) Quad mesh};
    \draw[arrow, rounded corners=4pt] (1.645, 1.066) |- ([xshift=-1pt]domain.west |- 0, 1.198);
    \node[note, fill=white, inner sep=2pt] at (3.056, 1.198) {cross field};
    \draw[black!35, line width=0.4pt] (0.020, 1.405) -- (2.025, 1.405); \node[stage] at (1.023, 1.455) {Cross field};
    \draw[black!35, line width=0.4pt] (2.205, 1.405) -- (4.848, 1.405); \node[stage] at (3.527, 1.455) {Loop extraction};
    \draw[black!35, line width=0.4pt] (5.038, 1.405) -- (5.919, 1.405); \node[stage] at (5.479, 1.455) {Parameterization};
    \draw[black!35, line width=0.4pt] (6.089, 1.405) -- (6.850, 1.405); \node[stage] at (6.470, 1.455) {Meshing};
    \end{tikzpicture}
    \vspace{-1.5em}
    \caption{
        \textbf{Overview.}
        \emph{Cross field:} a VLM draws quad topology on renders of the input (a); we lift the drawings to a 3D cross field following CrossLift~\cite{decatur2026look} and process it (b; colored dots mark singularities).
        \emph{Loop extraction:} we trace field lines from seed points (c, black dots), group the closed ones into families of parallel candidate loops (d, one color per family), and select one loop per family as a constraint (e).
        \emph{Parameterization:} guided by the processed cross field, we flatten the surface into the $uv$ plane so that grid lines along each constrained loop close (f, colored lines).
        \emph{Meshing:} the grid lines become the edges of the quad mesh, producing edge loops in the output (g).
    }
    \vspace{-0.5em}
    \label{fig:overview}
\end{figure*}

\mypara{Geometry-Driven Quad Remeshing.}
Most geometry-driven methods follow a three-stage pipeline~\cite{bommes2013quad,hu2021autoremesher}: synthesizing a smooth 3D direction (cross) field on the surface~\cite{ray2008nsymmetry,crane2010trivial,knoppel2013globally,vaxman2016directional} (including recent self-supervised neural formulations~\cite{dong2025neurcross}), mapping the mesh via field-aligned global parameterization~\cite{ray2006periodic,kalberer2007quadcover,bommes2009mixed,bommes2013integer,myles2014robust,campen2015quantized}, and extracting quads from the resulting integer grid~\cite{ebke2013qex}.
Parameterization-free alternatives bypass global UV cutting by optimizing local position fields directly on the surface~\cite{jakob2015instant,huang2018quadriflow}.
Because all of these methods rely purely on static geometric cues such as curvature alignment and isometric regularity, they excel on static shapes but cannot infer semantic function.
Flat yet deformable regions, such as closed eyelids or mouths, receive no concentric edge loops unless the geometry happens to suggest them.
While animation-aware quadrangulation~\cite{marcias2013animation} tailors quad layouts to input deformation sequences, such multi-pose examples are unavailable in typical workflows, where a single static, unrigged asset is remeshed prior to rigging and animation.

\mypara{Constrained and Feature-Guided Quad Remeshing.}
To impose higher-level structure, interactive systems let users manually sketch patch boundaries, quad strips, or guiding strokes~\cite{takayama2013sketch,campen2014dual,ebke2016interactively}, requiring tedious per-asset effort.
Automated feature-driven methods~\cite{bommes2009mixed,pietroni2021reliable} instead align mesh edges to input feature lines such as sharp creases.
This makes them closest to our setting, since candidate edge loops can be given to them as lines that require alignment, yet they treat each line as a strict positional constraint that fixes where mesh edges must lie on the surface.
Under dense loop sets, pinning curve segments to UV grid lines~\cite{bommes2009mixed} or partitioning the mesh along curves~\cite{pietroni2021reliable} over-constrains the layout, leading to mesh holes or degenerate and overlapping quads (see \cref{fig:position_fixing}).
Building on MIQ's parameterization solver~\cite{bommes2009mixed}, we enforce loop closure via a single linear constraint per family of loops without fixing surface positions, leaving the solver free to optimize loop placement and quad quality.

\mypara{Data-Driven and VLM-Guided Topology Generation.}
Edge loops around deformable semantic regions such as the eyes and mouth are dictated by how the character may move, so placing them requires priors beyond static geometry.
Supervised 3D methods predict cross fields~\cite{dielen2021learning,gao2024intrinsic,dong2025crossgen}, sparse singularities~\cite{zhang2026learning}, or vector fields for triangle retopology~\cite{li2026triflow}.
A parallel line of generative models instead synthesizes polygon or triangle~\cite{nash2020polygen,siddiqui2024meshgpt,chen2025meshanything,tang2025edgerunner,weng2025scaling,li2026meshflow} and native quad~\cite{liu2026quadgpt} meshes directly, but struggles to preserve input geometry or form concentric edge loops.
Both 3D paradigms are bottlenecked by scarce training data, relying on geometric pseudo-labels~\cite{dong2025crossgen}, single-template fits~\cite{loper2015smpl,bogo2017dynamic,dielen2021learning}, small artist-created datasets~\cite{gao2024intrinsic}, or web repositories with noisy topology~\cite{deitke2023objaverse,deitke2023objaversexl}.

More recently, CrossLift~\cite{decatur2026look} sidesteps 3D data scarcity by lifting multi-view VLM topology drawings into a 3D cross field, yet the loops it draws rarely survive into the final mesh.
First, noise introduced during 2D to 3D lifting can break the loops.
Second, the raw CrossLift field cannot be followed exactly by any parameterization, and repairing it can further distort the loops.
Third, even when the cross field contains a loop, rounding errors in the parameterization can prevent it from closing~\cite{bommes2013quad}, so the loop is lost in the final mesh.
Instead of trying to optimize the field for passive loop preservation, we extract candidate loops from the lifted field and impose them directly on the parameterization, so that more loops survive into the output mesh.

\section{Method}
\label{sec:method}

\newcommand{\meshfull}{\ensuremath{M=(V,E,F)}\xspace}
\newcommand{\mesh}{\ensuremath{M}\xspace}
\newcommand{\crossf}{\ensuremath{\mathcal{X}}\xspace}
\newcommand{\quadmesh}{\ensuremath{Q}\xspace}

Given an input triangle mesh \mesh, \ours generates an animation-ready quad mesh \quadmesh whose edges form closed edge loops around semantic features (\cref{fig:overview}).
We first obtain a guiding 3D cross field \crossf from multi-view VLM topology drawings following CrossLift~\cite{decatur2026look} (\cref{sec:field_lift}).
Three stages then turn \crossf into \quadmesh: processing the field to make it easier to parameterize (\cref{sec:field_process}), extracting candidate loop families from the field (\cref{sec:loop_extract}), and enforcing their closure as linear constraints during global parameterization (\cref{sec:loop_param}).
These three stages are independent of how \crossf is obtained and apply to any guiding cross field (see \cref{sec:exp_ablations}).
When the input mesh is symmetric, we enforce mirror symmetry in both geometry and topology across all stages (\cref{sec:symmetry}).

\subsection{Guiding Cross Field}
\label{sec:field_lift}

A cross field \crossf assigns two orthogonal tangent axes to every point on \mesh and is used to guide the edge directions when generating \quadmesh.
Following CrossLift~\cite{decatur2026look}, we obtain \crossf by rendering \mesh from six views and prompting a VLM to draw quad topology over each render (\cref{fig:overview} (a)).
The directions of the drawn lines are then projected onto \mesh and merged across views into a single cross field.
Each face also receives a confidence score reflecting how well the views agree.

\subsection{Field Processing}
\label{sec:field_process}

When a guiding cross field's directions cannot be aligned smoothly around a point, the field has a \emph{singularity}, which becomes an irregular vertex in \quadmesh (typically with three or five neighbors instead of four).
In practice, raw guiding fields---especially those lifted from multi-view images---contain noisy directions and poorly placed singularities that break edge loops, so we first process \crossf to make it suitable for parameterization (\cref{fig:overview} (b)).

\mypara{Unreliable directions.}
When \crossf comes with per-face confidence scores, as ours does (\cref{sec:field_lift}), we replace the field directions on the lowest-confidence 25\% of faces with the surface's principal curvature directions.
Principal curvature naturally wraps around and runs along cylindrical parts such as limbs, providing reliable edge flow where multi-view predictions disagree.

\mypara{Boundaries.}
Open boundaries of \mesh, such as the eye, mouth, and neck openings, always form boundary loops in \quadmesh, so \crossf must align with them.
We align \crossf with each boundary and, across the next $k$ rows of quads, with constant-distance curves from the boundary that form concentric rings around the opening.
This \emph{collar} creates up to $k$ concentric loops around every opening and pushes nearby singularities beyond it.
We place similar collars around the tips of thin protrusions such as fingers and horns.

\mypara{Singularities.}
We next remove spurious singularities and relocate poorly placed ones.
Field noise often creates closely spaced pairs of opposite singularities, corresponding to adjacent valence-3 and valence-5 vertices.
Although such a pair has no effect on the field farther away, loops passing between the two are lost or turn into spirals, so we eliminate opposite pairs closer than two quad edge lengths and locally smooth \crossf.
(See \cref{sec:supp_dipoles} for more details.)
Because parameterization places an integer number of quad rows between a singularity and a boundary, a singularity closer than one edge length forces the solver to collapse the gap, distorting nearby quads and breaking the loops around the boundary.
We move such singularities by $k$ edge lengths away from the boundary.
Increasing $k$ leaves room for more loops around an opening, but also overrides more of \crossf and pushes singularities into neighboring regions where they can break other loops.
We therefore run the rest of the pipeline for $k \in \{0, 4, 8, 12\}$ and keep the mesh with the highest weighted count of closed edge loops.
To avoid favoring meshes that stack many loops around one semantic region, we empirically assign weight $1$ to the first five loops in each set of parallel loops and $0.1$ to each additional loop.

\subsection{Loop Extraction}
\label{sec:loop_extract}

Because the edges of \quadmesh follow \crossf, an edge loop can form only where a field line of \crossf closes on itself.
We therefore search the processed field for closed field lines (\cref{fig:overview} (c)) to serve as candidate loops.
These candidates then become constraints (\cref{fig:overview} (e)) for the parameterization stage (\cref{sec:loop_param}) to enforce edge loops in \quadmesh.

\mypara{Tracing.}
We sample \emph{seed} points on \mesh spaced approximately 1.5 quad edge lengths apart.
From each seed, we trace a field line along each of the two axes of \crossf, continuing at each step in whichever of the four local field directions is closest to the current heading.
Residual field noise can prevent traces around a feature from returning to their exact starting point.
We accept a trace as closed if, after traveling at least 8 edge lengths, it returns within 2.5 edge lengths of its seed aligned within $25^\circ$ of its initial direction.
The remaining gap is then closed by connecting the trace's endpoints with a shortest path.
We represent each closed loop $\gamma$ as the chain of triangles it traverses.

\begin{figure}[t]
    \centering
    \includegraphics[width=0.8\columnwidth]{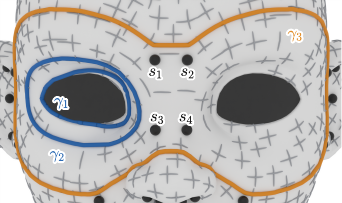}
    \caption{
        \textbf{Loop families.}
        Gray crosses denote the cross field, black dots denote the singularities, and the colored curves are closed field lines.
        $\gamma_1$ and $\gamma_2$ (blue) belong to one family: both enclose only one eye opening.
        $\gamma_3$ (orange) belongs to another family, as it also encloses the other eye opening and the singularities $s_1$ to $s_4$.
    }
    \vspace{-1.5em}
    \label{fig:loop_families}
\end{figure}

\mypara{Loop families.}
Dense seeding produces many parallel candidate loops around each feature (e.g., dozens of rings around the neck).
Two loops $\gamma$ and $ \gamma'$ belong to the same \emph{family}, if one can be continuously deformed into the other without crossing a singularity or mesh boundary.
Because each loop partitions \mesh into two regions, we test equivalence by comparing the sets of singularities $S(\gamma)$ and boundaries $B(\gamma)$ on one side, $\left(S(\gamma), B(\gamma)\right) = \left(S(\gamma'), B(\gamma')\right)$.
See \cref{fig:loop_families} for an example of two such families.
Since all loops in a family induce the same parameterization constraint (\cref{sec:loop_param}), we retain one representative loop per family.

\mypara{Filtering.}
Since we close traces that only nearly return to their seed, some candidates are not true loops: the field line actually spirals, coming back near its seed only after shifting sideways by several quad rows.
Forcing such spirals to close would shear the mesh.
We therefore discard candidates whose sideways shift per turn is too large.
See \cref{sec:supp_filter} for more details.

\subsection{Enforcing Loops in the Parameterization}
\label{sec:loop_param}

To turn \crossf into \quadmesh, we first compute a \emph{parameterization} (\cref{fig:overview} (f)): a map from \mesh to a 2D plane that assigns coordinates $(u, v)$ to every point, much like a UV map for texturing.
The parameterization is optimized so that the $u$ and $v$ axes follow the two directions of \crossf as closely as possible.
We then transfer the unit grid in this 2D domain (i.e., the lines where $u$ or $v$ is an integer) back onto \mesh.
These grid lines become the edges of \quadmesh, and their intersections become its vertices.
We base our parameterization on MIQ~\cite{bommes2009mixed} and extract the quads using QEx~\cite{ebke2013qex}, with a few modifications for robustness (see \cref{sec:supp_miq_qex}).

\begin{figure}[t]
    \centering
    \includegraphics[width=\columnwidth]{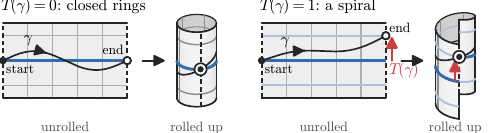}
    \caption{
        \textbf{Why grid lines may fail to close around a loop.}
        We cut a strip of the surface around a candidate loop $\gamma$ along a seam (dashed) and unroll it into the $uv$ plane, where grid lines are straight.
        The cut splits a single point on $\gamma$ into \emph{start} (filled dot) and \emph{end} (open circle), which rejoin when the strip is rolled back up.
        \textbf{Left:} the grid line through \emph{start} (blue) arrives right at \emph{end} ($T(\gamma) = 0$), so rolling up the strip closes each horizontal grid line into a ring (an edge loop).
        \textbf{Right:} \emph{end} lies one row above \emph{start} in $uv$, so the blue line arrives one row below \emph{end} ($T(\gamma) = 1$, red arrows).
        When rolled up, the two sides of the seam join one row apart and each grid line feeds into the next row (light blue), forming a single spiral instead of closed rings.
    }
    \vspace{-1em}
    \label{fig:shift}
\end{figure}

With this construction, an edge loop of \quadmesh is a grid line that closes on itself.
However, because the parameterization cannot follow \crossf exactly, small deviations accumulate even along a closed field line: a grid line traced once around a candidate loop $\gamma$ may return one or more rows away from where it started, causing surrounding grid lines to wind into a spiral instead of forming closed rings (\cref{fig:shift}).
We denote this sideways shift per turn by $T(\gamma)$, measured in grid rows.
Since $\gamma$ is represented as a closed chain of triangles $(f_0, \dots, f_{n-1})$, its total shift is the sum of the sideways steps across each triangle:
\begin{equation}
  T(\gamma) = \sum_{i=0}^{n-1} \mathbf{a}_i^{\top} \left( \mathbf{m}_i^{\mathrm{out}} - \mathbf{m}_i^{\mathrm{in}} \right),
  \label{eq:loop}
\end{equation}
where $\mathbf{m}_i^{\mathrm{in}}$ and $\mathbf{m}_i^{\mathrm{out}}$ are the points where $\gamma$ enters and leaves $f_i$ in that triangle's $(u, v)$ coordinates, and $\mathbf{a}_i$ is the unit vector along the grid axis ($\pm u$ or $\pm v$) pointing across $\gamma$ in $f_i$.
Note that these terms do not simply cancel: at the seams of a UV map, the same point can have different $(u, v)$ coordinates in two neighboring triangles (see \cref{fig:overview} (f)).

To enforce loop closure in \quadmesh, we require $T(\gamma) = 0$ for the representative loop $\gamma$ of each family and add this linear equation to the solver as a hard constraint, i.e., one that must hold exactly.
A single representative suffices because $T(\gamma)$ changes only when a loop moves across a singularity or a boundary, so all loops in a family share the same shift.
This constraint does not pin an edge loop to $\gamma$: it only ensures that the grid lines running alongside $\gamma$ close into loops, leaving the solver free to determine the number of loops and their placement.

\subsection{Symmetry}
\label{sec:symmetry}

Many characters are mirror-symmetric, and artists build symmetric quad meshes so that the left and right sides deform identically.
The stages above do not preserve this symmetry automatically, because \crossf is generally not symmetric even when \mesh is.
We therefore test whether \mesh has a mirror plane up to a small tolerance.
If so, we mirror \crossf from one side of the plane onto the other so that loop extraction runs on a symmetric field.
We then parameterize both sides jointly while constraining mirrored points to have mirrored $(u, v)$ coordinates, making every grid line on one side the reflection of a grid line on the other.
In contrast, meshing one side alone and mirroring the result would produce distorted quads along the mirror plane, where edges meet the plane at arbitrary angles.
With symmetry enforced across all stages, \quadmesh is exactly symmetric in both geometry and topology. 
See \cref{sec:supp_symmetry} for more details.

\section{Experiments}
\label{sec:experiments}

We evaluate \ours in three ways.
We first compare with prior methods on edge-loop recovery and static mesh quality (\cref{sec:exp_comparison}).
We then evaluate how the generated meshes deform when animated (\cref{sec:exp_animation}), and finally ablate our key components and test \ours across alternative guiding cross fields (\cref{sec:exp_ablations}).

\subsection{Setup}
\label{sec:exp_setup}

\mypara{Data.}
High-quality quad meshes made by artists are scarce: existing collections~\cite{dielen2021learning,gao2024intrinsic} cover only a few distinct topologies and lack the variety of characters built for animation.
We therefore curate 101 artist-created, animation-ready meshes to serve as ground truth: 80 characters from Mixamo~\cite{mixamo}, 18 characters from Blender Studio~\cite{blenderstudio}, and 3 animals from Sketchfab~\cite{sketchfab}.
These assets span a wide range of shapes and topologies, from humans to alien creatures, whales, and horses.
The Blender Studio characters also include production face rigs, which we use in \cref{sec:exp_animation}.
We convert every asset into a 20k-vertex triangle mesh as input to all methods, ensuring that none has access to the ground-truth quads.

\mypara{Baselines.}
We compare against two representative methods.
AutoRemesher~\cite{hu2021autoremesher} is a widely used open-source, geometry-driven quad remesher that computes its own cross field directly from the input surface.
We run its default configuration, changing only the target quad count.
CrossLift~\cite{decatur2026look} is a state-of-the-art VLM-based method that focuses on estimating the cross field: it lifts multi-view topology drawings into 3D and extracts the quad mesh with off-the-shelf MIQ~\cite{bommes2009mixed} and QEx~\cite{ebke2013qex}.
Both CrossLift and \ours start from the same VLM drawings, generated with Nano-Banana~2~\cite{google2026nanobanana2}, and the same lifted cross field (\cref{sec:field_lift}), differing only in how this field is converted into a quad mesh (\cref{sec:field_process,sec:loop_extract,sec:loop_param}).
We configure all methods to target the same quad count as the artist's mesh.

\mypara{Metrics.}
We report five static metrics and two animation metrics.
\textbf{Loops} is the percentage of the artist's closed edge loops that a \emph{single} closed edge loop of the output closely follows for at least 80\% of its length.
Requiring a single continuous loop prevents a dense grid from scoring well merely by having edges near every artist loop.
The \emph{edge direction error} (\textbf{Edge dir.}) is the mean angle between the output's edges and the artist's nearby edge directions, from $0^\circ$ (aligned) to $45^\circ$ (diagonal).
We measure mesh quality by the mean \emph{scaled Jacobian} (\textbf{SJ})~\cite{knupp2001algebraic}, which equals $1$ when every quad is a rectangle; surface fidelity by the \emph{Chamfer distance} (\textbf{CD})~\cite{fan2017point} to the input; and computational cost by the average runtime per mesh (\textbf{Time}).
For animation, the \emph{normal error} (\textbf{Normal err.}) measures how far the surface normals of a posed output deviate from those of the posed artist mesh, and \textbf{Lowest} is the percentage of rig controls on which a method achieves the lowest normal error.
See \cref{sec:supp_eval_details} for exact metric definitions.

\subsection{Comparison with Prior Methods}
\label{sec:exp_comparison}

\begin{table}[t]
    \caption{
        \textbf{Baseline comparison.}
        \ours reproduces the most edge loops, with the best edge alignment and quad quality (\emph{Static}: 101 meshes), and deforms closest to the artist's mesh under face rigs (\emph{Animation}: 10 characters).
        \emph{Artist}: ground-truth meshes.
    }
    \vspace{-0.5em}
    \label{tab:main_results}
    \centering
    \setlength{\tabcolsep}{2.7pt}
    \newcommand{\hd}[2]{\begin{tabular}[b]{@{}c@{}}#1\\ #2\end{tabular}}
    \resizebox{\columnwidth}{!}{%
    \begin{tabular}{lccccccc}
        \toprule
         & \multicolumn{5}{c}{\textbf{Static}} & \multicolumn{2}{c}{\textbf{Animation}} \\
        \cmidrule(lr){2-6} \cmidrule(lr){7-8}
        Method & \hd{Loops}{(\%) $\uparrow$} & \hd{Edge dir.}{($^\circ$) $\downarrow$} & \hd{SJ}{$\uparrow$} & \hd{CD}{($\times 10^{-3}$) $\downarrow$} & \hd{Time}{(s) $\downarrow$} & \hd{Normal}{err.\ ($^\circ$) $\downarrow$} & \hd{Lowest}{(\%) $\uparrow$} \\
        \midrule
        CrossLift~\cite{decatur2026look} & 11.8 & 12.1 & 0.907 & \textbf{1.69} & 732.1 & 5.1 & 27 \\
        AutoRemesher~\cite{hu2021autoremesher} & 26.0 & 11.3 & 0.942 & 4.52 & \textbf{8.4} & 7.8 & 13 \\
        \rowcolor{gray!12} \ours (Ours) & \textbf{36.0} & \textbf{10.7} & \textbf{0.969} & 2.16 & 89.8 & \textbf{4.0} & \textbf{61} \\
        \midrule
        Artist & 100.0 & 0.0 & 0.913 & 0.23 & -- & -- & -- \\
        \bottomrule
    \end{tabular}%
    }
    \vspace{-0.5em}
\end{table}

\begin{figure}[t]
    \centering
    \colorlet{oursgrey}{gray!12}   %
    \begin{tikzpicture}[x=1in, y=1in]
        \node[anchor=north west, inner sep=0] at (0, 0) {\includegraphics[width=3.25in]{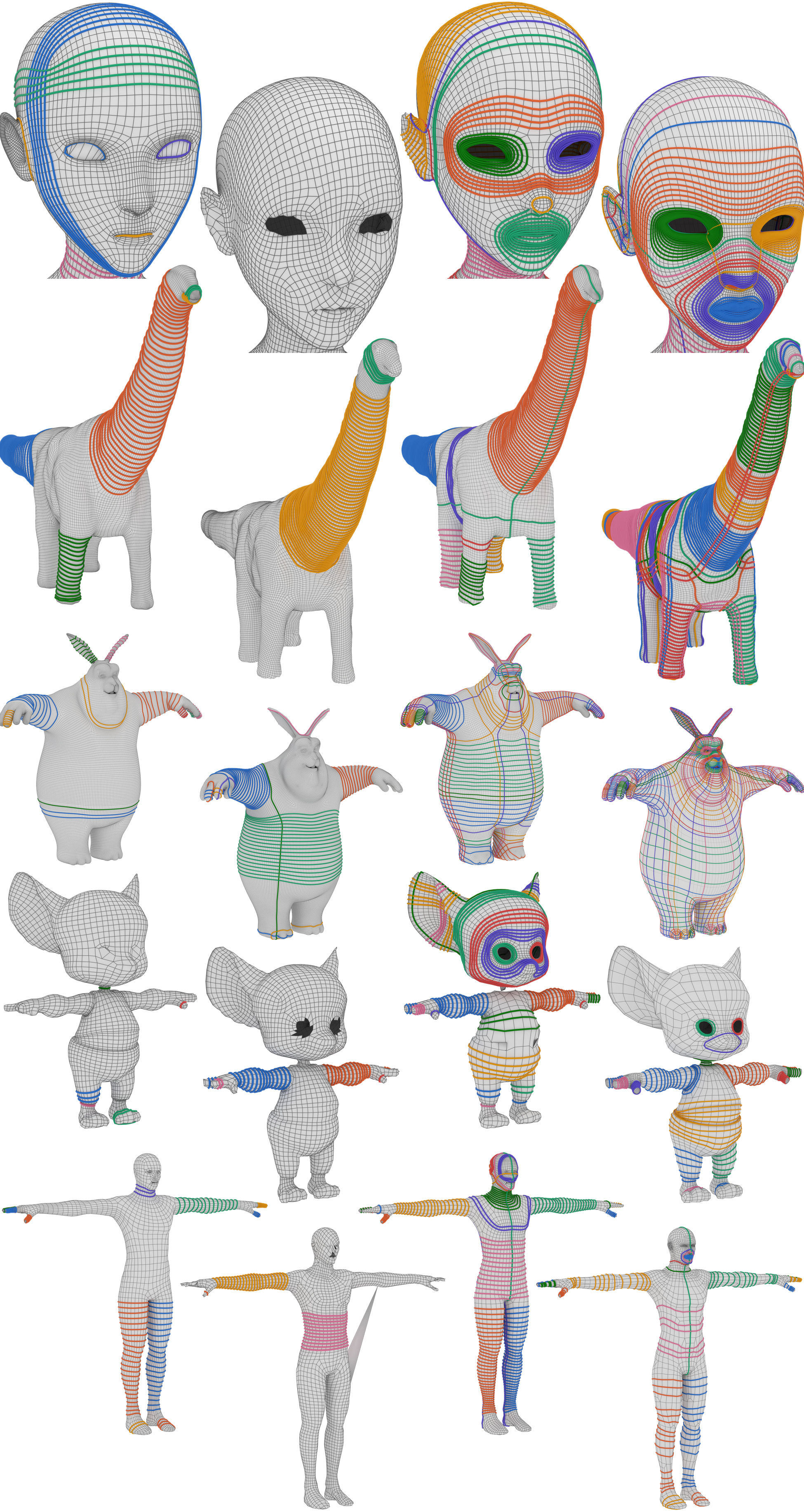}};
        \node[anchor=base, inner sep=0] at (0.406, 0.105) {\footnotesize AutoRemesher};
        \draw[line width=0.3pt] (0.030, 0.045) -- (0.782, 0.045);
        \node[anchor=base, inner sep=0] at (1.219, 0.105) {\footnotesize CrossLift};
        \draw[line width=0.3pt] (0.843, 0.045) -- (1.595, 0.045);
        \fill[oursgrey] (1.655, 0.045) rectangle (2.408, 0.235);
        \node[anchor=base, inner sep=0] at (2.031, 0.105) {\footnotesize \ours};
        \draw[line width=0.3pt] (1.655, 0.045) -- (2.408, 0.045);
        \node[anchor=base, inner sep=0] at (2.844, 0.105) {\footnotesize Artist};
        \draw[line width=0.3pt] (2.467, 0.045) -- (3.220, 0.045);
    \end{tikzpicture}
    \vspace{-1.5em}
    \caption{
        \textbf{Qualitative examples of remeshing results.}
        Each row shows the same mesh remeshed by AutoRemesher~\cite{hu2021autoremesher}, CrossLift~\cite{decatur2026look}, and \ours (ours), with the artist's original mesh in the rightmost column.
        The two baselines leave most of the eyes, mouth, and limbs without loops, while \ours places loops around them and comes closest to the artist's mesh.
        Each color marks one family of parallel loops.
    }
    \vspace{-1.75em}
    \label{fig:results_qualitative}
\end{figure}

\Cref{tab:main_results} (\emph{static}) shows that \ours outperforms prior methods in both topological alignment and mesh quality.
\ours and AutoRemesher return a mesh for every input, while CrossLift fails on one, which we leave out of its averages.
\ours reproduces 36.0\% of the artist's edge loops, over a third more than AutoRemesher (26.0\%) and three times as many as CrossLift (11.8\%).
As \cref{fig:results_qualitative} shows, \ours forms clean concentric rings around the eyes, mouth, and limbs, many of which the baselines miss.
\ours also follows the artist's edge directions most closely ($10.7^\circ$, vs.\ $11.3^\circ$ for AutoRemesher and $12.1^\circ$ for CrossLift) and produces the best-shaped quads ($0.969$ \textbf{SJ}, vs.\ $0.942$ and $0.907$, respectively), showing that closing loops does not come at the expense of quad quality.
On surface fidelity, \ours cuts AutoRemesher's \textbf{CD} by more than half ($2.16$ vs.\ $4.52$), while CrossLift achieves the lowest error ($1.69$).
Since \ours and CrossLift share the same cross field, our gains in loop recovery and quad quality come entirely from how we turn it into a mesh, demonstrating the effectiveness of our approach.

\subsection{Animation}
\label{sec:exp_animation}

\begin{figure*}[t]
    \centering
    \setlength{\fboxsep}{1pt}
    \renewcommand{\arraystretch}{0.5}   %
    \newcommand{\cell}[1]{\includegraphics[height=0.689in]{figures/imgs/deform_#1.jpg}}
    \definecolor{notegrey}{HTML}{3A3A3A}
    \colorlet{oursgrey}{gray!12}   %
    \newcommand{\notecell}[2]{\cell{#1}\llap{\raisebox{3pt}{\colorbox{notegrey}{\color{white}\fontsize{5.5}{6}\selectfont #2}}\hspace{2pt}}}
    \newcommand{\methodrow}[2]{\rotatebox{90}{\makebox[#1][c]{\scriptsize #2}}}
    \begin{tabular}{@{}c@{\hspace{0.08in}}c@{\hspace{0.03in}}c@{\hspace{0.08in}}c@{\hspace{0.08in}}c@{\hspace{0.08in}}c@{\hspace{0.03in}}c@{\hspace{0.08in}}c@{}}
        \rule{0pt}{10pt} & \multicolumn{2}{@{}c@{\hspace{0.08in}}}{\small \hspace*{0.091in}Emo} & {\small \hspace*{0.129in}Einar} & {\small \hspace*{0.104in}Sintel} & \multicolumn{2}{@{}c@{\hspace{0.08in}}}{\small Rabbit\hspace*{0.016in}} & {\small \hspace*{0.169in}Old man} \\[-1pt]
        \rule{0pt}{8pt} & {\scriptsize \hspace*{0.091in}Eyes down} & {\scriptsize \hspace*{0.091in}Jaw open} & {\scriptsize \hspace*{0.129in}Lids closed} & {\scriptsize \hspace*{0.104in}Lids closed} & {\scriptsize Wink\hspace*{0.016in}} & {\scriptsize Lip rolled in\hspace*{0.016in}} & {\scriptsize \hspace*{0.169in}Frown} \\[2pt]
        \methodrow{0.689in}{AutoRemesher~\cite{hu2021autoremesher}} &
        \notecell{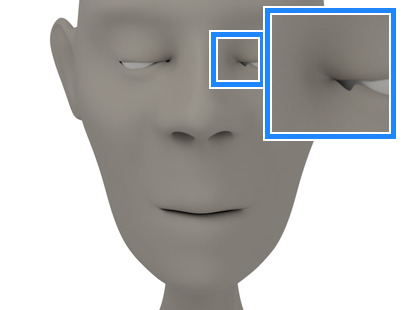}{21.4$^\circ$} &
        \notecell{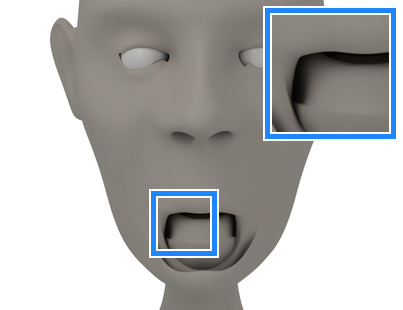}{78.4$^\circ$} &
        \notecell{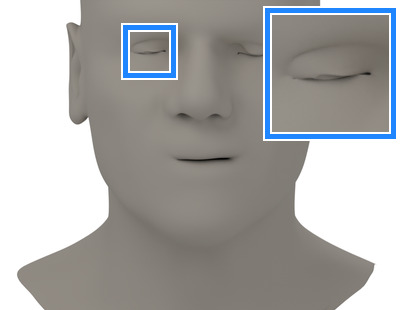}{39.9$^\circ$} &
        \notecell{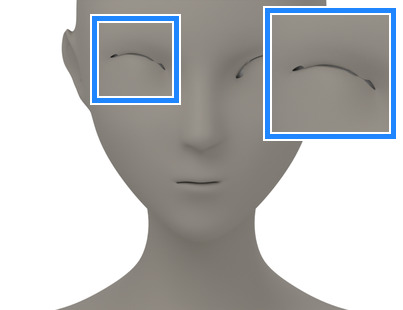}{31.5$^\circ$} &
        \notecell{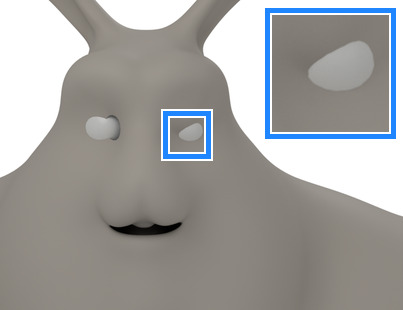}{79.9$^\circ$} &
        \notecell{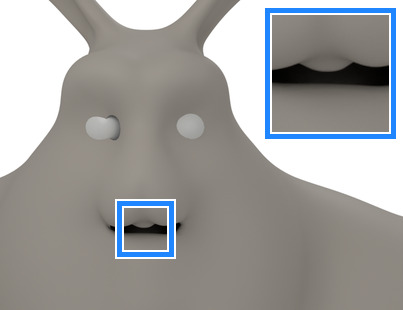}{23.8$^\circ$} &
        \notecell{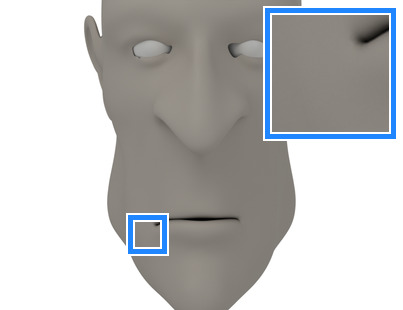}{22.0$^\circ$} \\[0.06in]
        \methodrow{0.689in}{CrossLift~\cite{decatur2026look}} &
        \notecell{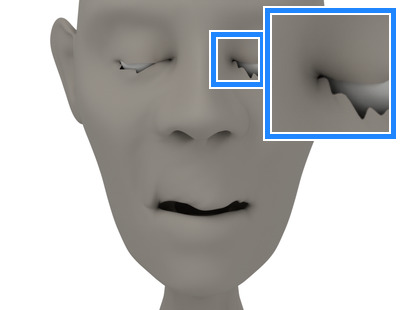}{11.7$^\circ$} &
        \notecell{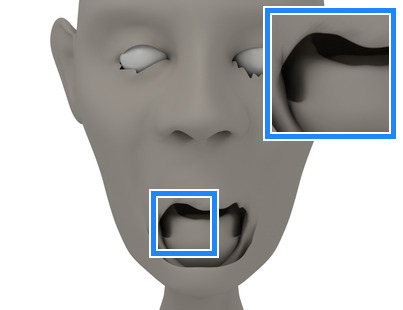}{31.1$^\circ$} &
        \notecell{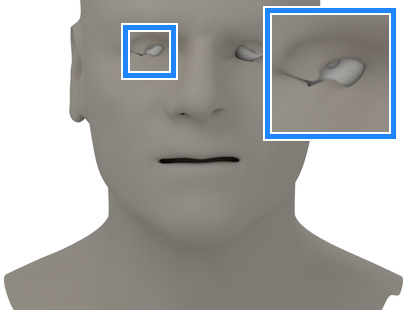}{36.2$^\circ$} &
        \notecell{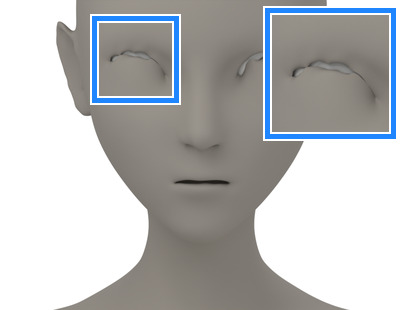}{27.9$^\circ$} &
        \notecell{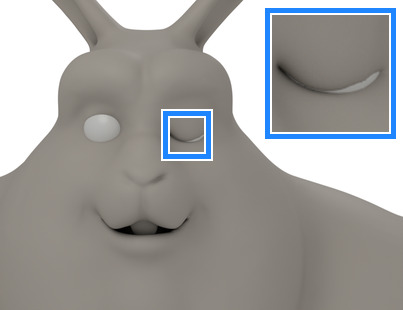}{30.7$^\circ$} &
        \notecell{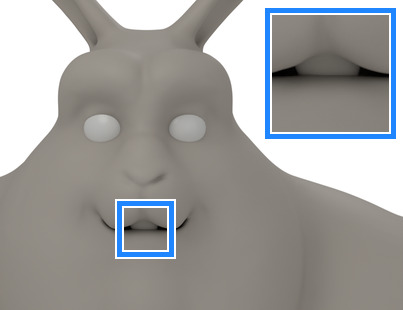}{18.0$^\circ$} &
        \notecell{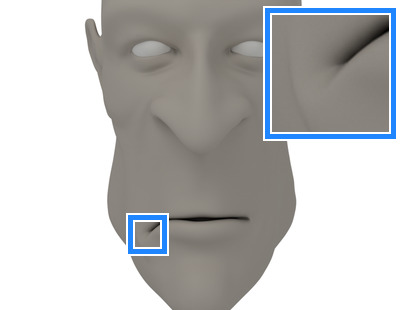}{8.7$^\circ$} \\[0.06in]
        \rotatebox{90}{\setlength{\fboxsep}{2pt}\colorbox{oursgrey}{\makebox[0.689in][c]{\scriptsize \ours}}} &
        \notecell{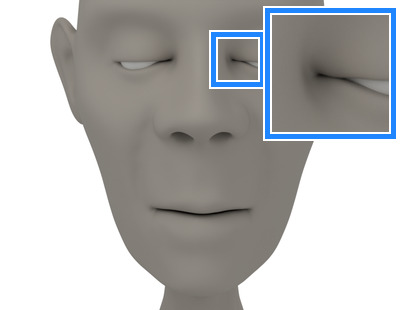}{5.0$^\circ$} &
        \notecell{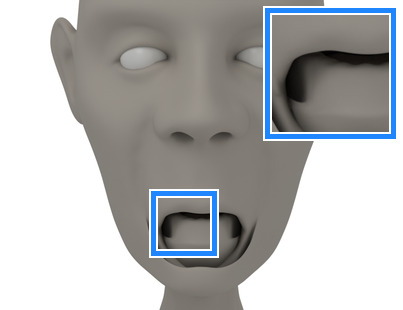}{13.2$^\circ$} &
        \notecell{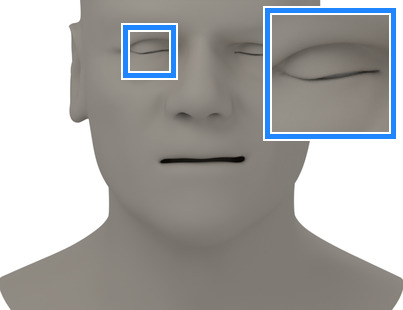}{16.4$^\circ$} &
        \notecell{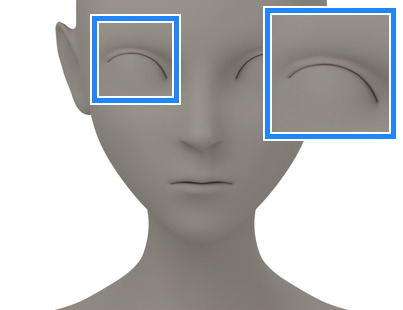}{6.3$^\circ$} &
        \notecell{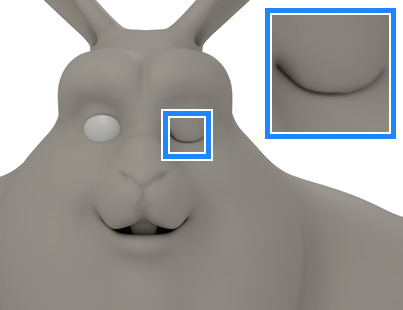}{15.1$^\circ$} &
        \notecell{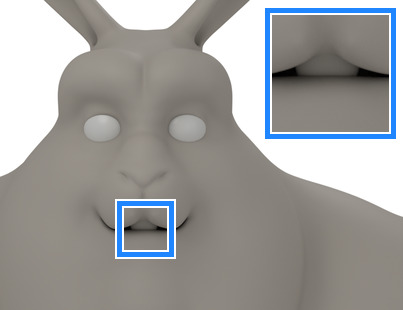}{11.7$^\circ$} &
        \notecell{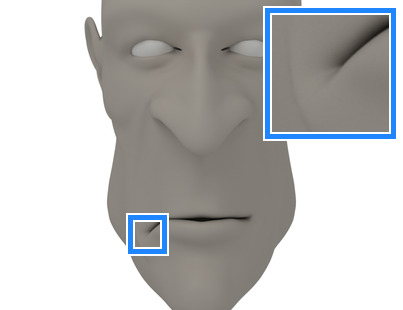}{5.6$^\circ$} \\
        \specialrule{0.4pt}{0.04in}{0.04in}
        \methodrow{0.689in}{Artist} &
        \cell{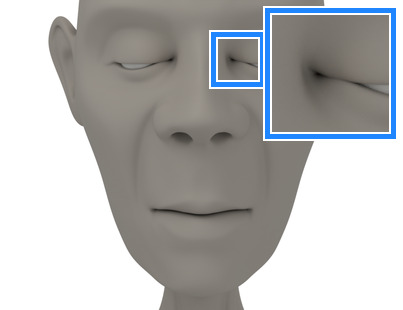} &
        \cell{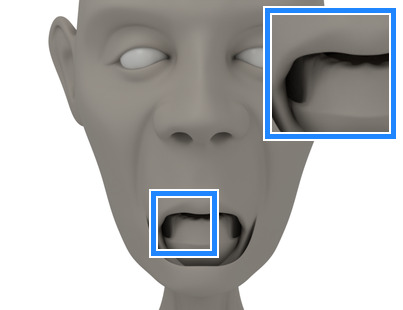} &
        \cell{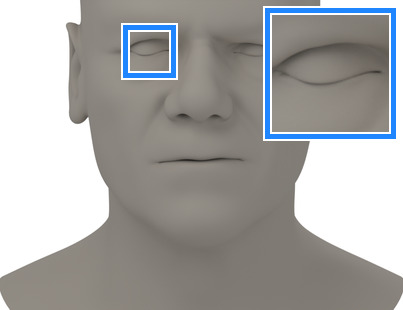} &
        \cell{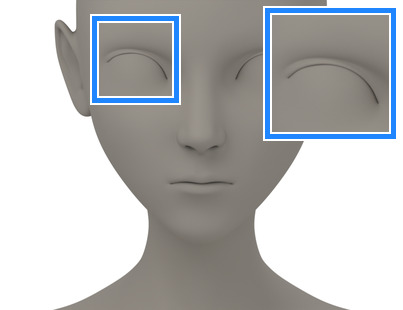} &
        \cell{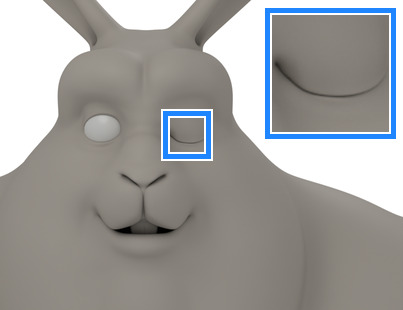} &
        \cell{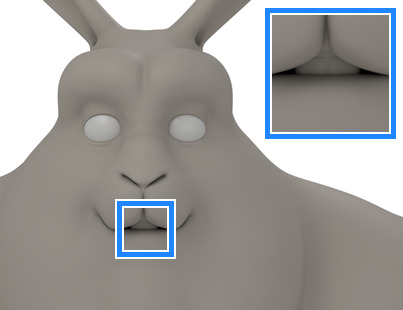} &
        \cell{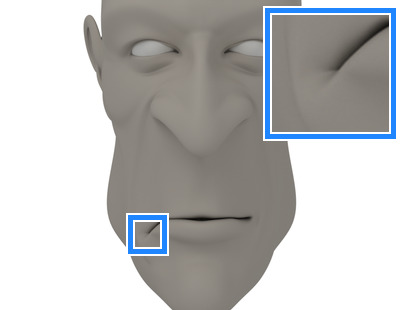} \\[0.02in]
    \end{tabular}
    \vspace{-0.5em}
    \caption{
        \textbf{Deformation under face rigs.}
        Each character's rig drives the artist's mesh (bottom row), and the three remeshes follow the same motion.
        \ours (ours) keeps eyelids and lips close to the artist's where the baselines tear, stay open, or lose their shape (zoom-ins).
        It also achieves the lowest normal error in every pose shown (corner numbers; lower is better).
    }
    \vspace{-0.5em}
    \label{fig:results_rigs}
\end{figure*}

A mesh can match the artist's at rest and still deform poorly, so we also evaluate the generated meshes under animation.

\mypara{Face rigs.}
We test on the production face rigs of 10 Blender Studio characters, spanning 245 controls that range from closing the eyelids and opening the jaw to full facial expressions.
Since each rig drives only the artist's mesh, we attach each output vertex to the closest point on the artist's surface with a matching normal and let it follow that point as each control is posed.
All outputs thus receive the exact same motion and differ only in how their topology accommodates the deformation.
\ours deforms closest to the artist's meshes (\cref{tab:main_results}, \emph{animation}): its median \textbf{Normal err.} is $4.0^\circ$, below CrossLift ($5.1^\circ$) and about half of AutoRemesher ($7.8^\circ$), and it has the lowest error (\textbf{Lowest}) on 61\% of the controls (vs.\ 27\% and 13\%, respectively).
\Cref{fig:results_rigs} shows seven of these poses alongside the artist's reference mesh (bottom row), with each pose's normal error in the corner of its panel.
\ours has the lowest error in every column, often by a wide margin (\textit{Sintel}: $6.3^\circ$ vs.\ $27.9^\circ$ and $31.5^\circ$).
The clearest differences are at the eyes: when they close, CrossLift's lids tear (\textit{Einar}, \textit{Sintel}) and AutoRemesher's break or stay open (\textit{Sintel}, \textit{Rabbit}), whereas ours close as smoothly as the artist's.
The mouth tells the same story: CrossLift's lip line turns jagged when the jaw opens (\textit{Emo}) and AutoRemesher's stops short of the corner in a frown (\textit{Old man}), while ours cleanly follows the artist's.
These are the regions where \ours has edge loops while the baselines mostly miss them (\cref{fig:results_qualitative}), showing that recovering edge loops enables better deformation.

\begin{table}[t]
    \caption{
        \textbf{\ours with other guiding fields.}
        On all 101 meshes, \ours recovers a third more loops from AutoRemesher's field than AutoRemesher itself (34.5\% vs.\ 26.0\% in \cref{tab:main_results}), showing that our method does not rely on the VLM-lifted field.
        Given the artist's field, loop recovery rises further to 44.4\%.
    }
    \vspace{-0.5em}
    \label{tab:field_comparison}
    \centering
    \footnotesize
    \setlength{\tabcolsep}{0pt}
    \newcommand{\hd}[2]{\begin{tabular}[b]{@{}c@{}}#1\\ #2\end{tabular}}
    \begin{tabular*}{\columnwidth}{@{\extracolsep{\fill}}lccccc@{}}
        \toprule
         & \hd{Loops}{(\%) $\uparrow$} & \hd{Edge dir.}{($^\circ$) $\downarrow$} & \hd{SJ}{$\uparrow$} & \hd{CD}{($\times 10^{-3}$) $\downarrow$} & \hd{Time}{(s) $\downarrow$} \\
        \midrule
        \ours (Ours) & 36.0 & 10.7 & 0.969 & \textbf{2.16} & \textbf{89.8} \\
        \midrule
        w/ AutoRemesher's field & 34.5 & 11.6 & \textbf{0.972} & 2.23 & 105.7 \\
        w/ artist's field & \textbf{44.4} & \textbf{8.8} & 0.960 & 2.45 & 110.0 \\
        \bottomrule
    \end{tabular*}
    \vspace{-1.2em}
\end{table}

\begin{figure}[t]
    \centering
    \includegraphics[width=\linewidth]{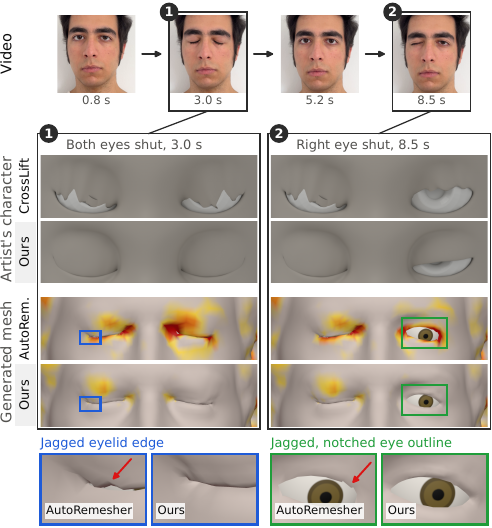}
    \caption{
        \textbf{Driving remeshed characters from video.}
        We drive an artist's character with tracked eye closure and pose a generated mesh to the same blink and wink.
        Compared to ours, CrossLift's eyelids tear on the character and AutoRemesher's become jagged and notched on the generated mesh (close-ups below).
        Heatmaps show deviation from the posed original mesh (red is worst).
    }
    \label{fig:demo_tracking}
\end{figure}

\mypara{Animation from video.}
Finally, we animate remeshed characters from a monocular video (\cref{fig:demo_tracking}).
Given a video of a person blinking and winking (recorded with consent), we use a face tracker~\cite{lugaresi2019mediapipe} to measure how far each eye is closed in every frame.
On an artist's character, we use the tracked values to drive the eyelid controls of the artist's rig and transfer the motion to CrossLift's mesh and ours as above.
When an eye is shut, CrossLift's eyelids tear and leave the eyeball exposed, whereas ours close completely.
We also test on a mesh generated with Meshy~\cite{meshy}, which comes with no rig or artist topology.
We remesh it with AutoRemesher and \ours, build an identical eyelid rig on the original mesh and each remesh, and pose all three into the blink and wink shown in the video.
AutoRemesher's eyelids come out jagged and notched, whereas ours stay smooth.
Together, these examples illustrate the practical benefit of \ours for animation pipelines across both artist-made and generated characters.

\subsection{Ablations}
\label{sec:exp_ablations}

\mypara{Other cross fields.}
To test whether \ours relies on a VLM-lifted field, we run it on two other guiding fields (\cref{tab:field_comparison}).
The first is AutoRemesher's field, computed from the surface alone without a VLM.
The second is the artist's own field, transferred from the ground-truth quads onto the input to show what a more accurate field gives.
\ours returns a valid mesh for every input across all three fields.
On AutoRemesher's field, it reproduces 34.5\% of the artist's loops, nearly as many as on CrossLift's field (36.0\%) and a third more than AutoRemesher itself obtains from the same field (26.0\% in \cref{tab:main_results}).
Our advantage over AutoRemesher therefore does not rely on the VLM-lifted field: it comes from how \ours turns a field into a quad mesh.
At the same time, a more accurate field helps further: with the artist's field, \ours reproduces 44.4\% of the loops and its edge direction error drops from $10.7^\circ$ to $8.8^\circ$.

\begin{table}[t]
    \caption{
        \textbf{Ablation of pipeline components.}
        On the 58 mirror-symmetric meshes, field processing and loop constraints nearly double loop recovery.
        At some cost in surface fidelity, symmetry recovers even more loops and makes the output exactly symmetric.
        \emph{Mirror}: mean distance from each vertex's mirror image to the nearest vertex, in edge lengths ($h$).
    }
    \vspace{-0.5em}
    \label{tab:ablation}
    \centering
    \footnotesize
    \setlength{\tabcolsep}{0pt}
    \newcommand{\hd}[2]{\begin{tabular}[b]{@{}c@{}}#1\\ #2\end{tabular}}
    \begin{tabular*}{\columnwidth}{@{\extracolsep{\fill}}ccccccc@{}}
        \toprule
        \hd{Field proc. \&}{Loop constr.} & \hd{Sym-}{metry} & \hd{Loops}{(\%) $\uparrow$} & \hd{Edge dir.}{($^\circ$) $\downarrow$} & \hd{SJ}{$\uparrow$} & \hd{CD}{($\times 10^{-3}$) $\downarrow$} & \hd{Mirror}{($h$) $\downarrow$} \\
        \midrule
         &  & 15.2 & 11.0 & 0.954 & 2.74 & 0.538 \\
        \checkmark &  & 30.0 & 10.9 & 0.966 & \textbf{2.00} & 0.414 \\
        \checkmark & \checkmark & \textbf{33.0} & \textbf{10.3} & \textbf{0.968} & 2.55 & \textbf{0.000} \\
        \bottomrule
    \end{tabular*}
    \vspace{-1em}
\end{table}

\mypara{Pipeline components.}
\Cref{tab:ablation} ablates our components on the 58 meshes detected as mirror-symmetric.
Without field processing, loop constraints, or symmetry, meshing the guiding field directly reproduces only 15.2\% of the artist's loops.
Adding field processing and loop constraints nearly doubles this to 30.0\%, while also improving quad quality (\textbf{SJ} from 0.954 to 0.966) and surface fidelity (\textbf{CD} from 2.74 to 2.00).
At some cost in \textbf{CD} ($2.55$ vs.\ $2.00$), enforcing symmetry raises loop recovery to 33.0\% (+3.0 points), brings the edges closer to the artist's directions ($10.3^\circ$ vs.\ $10.9^\circ$), and makes the output exactly symmetric: the mean distance from each vertex's mirror image to the nearest vertex drops from 0.41 edge lengths to zero.
Together, these components more than double the loops recovered from the same guiding field (from 15.2\% to 33.0\%), confirming our design choices and showing that they are essential to \ours's performance.

\section{Conclusion}
\label{sec:conclusion}

We presented \ours, a method that brings edge loops into classical field-based quad remeshing.
Rather than leaving loops to emerge from a cross field on their own, \ours traces candidate loops in a VLM-lifted cross field and closes them into rings with lightweight linear constraints on the parameterization, without fixing where they lie.
On 101 artist-created meshes, \ours reproduces 36.0\% of the artist's edge loops (vs.\ 26.0\% for AutoRemesher and 11.8\% for CrossLift) while producing the best-shaped quads.
When animated with production face rigs, our meshes also deform closest to the artist's, most visibly around the eyes and mouth.
Our meshing pipeline helps on other cross fields as well: on AutoRemesher's own field, \ours reproduces 34.5\% of the loops, vs.\ 26.0\% for AutoRemesher itself.
Together, these results demonstrate that explicitly enforcing edge loops brings automatic quad remeshing a step closer to the animation-ready topology that artists build by hand.

\begin{figure}[t]
    \centering
    \includegraphics[width=\linewidth]{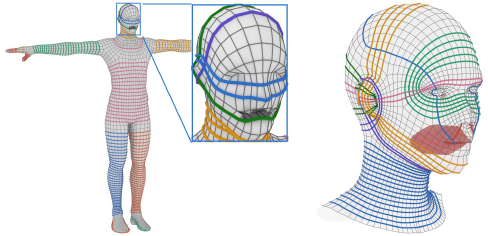}
    \vspace{-1.5em}
    \caption{
        \textbf{Failure cases.}
        \textbf{Left:} the limited resolution of the lifted cross field, combined with the remesher's uniform quad size, sometimes makes small loops in a large mesh (such as eyes in a full-body mesh) difficult to produce.
        \textbf{Right:} the character's mouth opens into a pocket inside the head (red, shown through the surface) that none of the VLM drawings shows, so the cross field has no guidance there and no loop forms around the mouth.
    }
    \vspace{-1em}
    \label{fig:limitations}
\end{figure}

\mypara{Limitations.}
Despite its gains, \ours still reproduces fewer than half of the artist's loops (\cref{fig:limitations}).
It is also slower than purely geometric remeshers, with meshing alone taking over a minute per mesh rather than seconds.
Promising directions for future work include extracting more structure from the VLM's drawings (e.g., where irregular vertices should be placed), speeding up the parameterization, and preserving fine geometric detail by adapting quad density to surface curvature.

\section*{Acknowledgements}
This work was funded in part by a Canada Research Chair, NSERC Discovery Grants, and enabled by support from the Digital Research Alliance of Canada, and an NVIDIA Academic Grant Award. We thank Denys Iliash, Yizheng Xie, and George Shramko for helpful discussions.

{
    \small
    \bibliographystyle{ieeenat_fullname}
    \bibliography{main}
}

\clearpage
\maketitlesupplementary
\appendix
\crefalias{section}{appendix}
\crefalias{subsection}{subappendix}
\crefalias{subsubsection}{subsubappendix}

We provide additional implementation details of our method in \cref{sec:supp_impl_details}, details on our evaluation protocol and metrics in \cref{sec:supp_eval_details}, and additional qualitative results in \cref{sec:supp_extra_results}.

\section{Implementation Details}
\label{sec:supp_impl_details}

\subsection{Canceling Singularity Dipoles}
\label{sec:supp_dipoles}
\begin{figure}[b]
    \centering
    \includegraphics[width=\columnwidth]{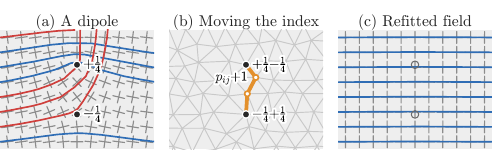}
    \caption{    \textbf{Canceling a dipole.}
    (a) The field lines that run into a pair of opposite singularities are turned off their row (red).
    (b) We change the period jumps along the shortest edge path between the two (orange), which cancels both.
    (c) After the field is refitted, every field line keeps its row.
    }
    \label{fig:supp_dipoles}
\end{figure}

A \textbf{dipole} is a pair of singularities of index $+\frac{1}{4}$ and $-\frac{1}{4}$ (valence 3 and 5).
Although their indices cancel, a grid line passing between them is shifted, so a loop through the pair cannot close (\cref{fig:supp_dipoles} (a)). We cancel every pair closer than two local quad edge lengths, choosing the closest pairs first.
The period jump $p_{ij} \in \{0,1,2,3\}$ counts the quarter turns that match the cross of triangle $i$ to that of its neighbor $j$. We add one to it on every edge of the shortest edge path between the two singularities, which changes the index only at the two ends of the path and cancels both (\cref{fig:supp_dipoles} (b)). We then refit the field directions to the new period jumps by least squares, with a term that keeps them close to the original field (\cref{fig:supp_dipoles} (c)).

\subsection{Filtering Candidate Loops}
\label{sec:supp_filter}
\begin{figure}[b]
    \centering
    \includegraphics{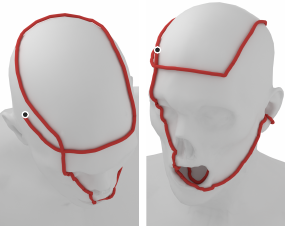}
    \caption{    \textbf{A discarded candidate loop}, from above (left) and the front (right).
    After one turn around the crown, the field line from a seed (dot) runs down the face instead of closing ($|T(\gamma)| = 8.4$, above the threshold of 4.4).
    }
    \label{fig:supp_filtered}
\end{figure}

To distinguish noisy loops from true spirals, we first solve an unconstrained parameterization and measure each family's \emph{drift} $T(\gamma)$, defined in \cref{eq:loop} as the number of quad rows a grid line shifts over one full turn around $\gamma$.
Small drift reflects field noise that can be safely corrected, so we retain a family only if $|T(\gamma)| \le \min(4,\, 0.08\, L(\gamma)) + 0.5$, where $L(\gamma)$ is the loop length in quad edge lengths.
Allowing this threshold to grow with $L(\gamma)$ up to a cap accounts for directional noise accumulating along longer loops.
\Cref{fig:supp_filtered} shows a candidate that this filter discards.

\subsection{MIQ and QEx Modifications}
\label{sec:supp_miq_qex}

Plain MIQ~\cite{bommes2009mixed} and QEx~\cite{ebke2013qex} are fragile on character meshes, so we modify both, incorporating improvements from more recent methods. 

\mypara{Parametrization.} Instead of a single global quad size, we use a per-face size, the field's \emph{conformal scale}: the size that lets square quads follow the field most closely, growing where its lines spread apart and shrinking where they converge. Where thin parts, such as legs, lose their quads, we make the quads smaller there and solve again. Every boundary edge is held to a grid line, so that openings such as the eyes are bordered by quads. Crease chains shorter than two quads are left free, and sliver triangles are collapsed before solving, since both fold the parametrization. Following AutoRemesher~\cite{hu2021autoremesher}, sharp creases ($>90^\circ$) within $10^\circ$ of a field axis are held to grid lines to preserve features; the curl is corrected through the field's angle and scale instead of stiffening; singularities are placed on integer points through even translations instead of explicit rounding; and all integers are rounded at once instead of greedily~\cite{bommes2012practical}.

\mypara{Extraction.} To obtain a valid quad mesh, we drop non-quad faces, remove non-manifold quads, and untangle folded quads on the surface. Interior holes are split into quads, while boundary openings are left open for the loops to surround.

\subsection{Symmetry}
\label{sec:supp_symmetry}
\begin{figure}[t]
    \centering
    \includegraphics[width=\columnwidth]{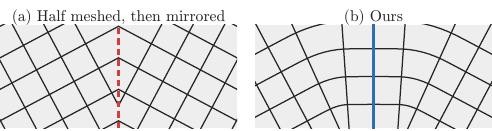}
    \caption{    \textbf{Quads at the mirror plane.}
    (a) Meshing one half and mirroring the quads kinks the grid lines at the plane $P$ (dashed) and cuts the quads along it.
    (b) Ours: $P$ lies on a grid line and becomes an edge loop (blue), which the other grid lines cross at right angles.
    }
    \label{fig:supp_symmetry}
\end{figure}

\mypara{Mirror plane.} Let $h$ be the target quad edge length.
We call \mesh symmetric in a plane $P$ if mirroring the face centers in $P$ moves none of them farther than $0.5h$ from \mesh, and those farther than $0.25h$ cover at most 1\% of its area.
We test the three coordinate planes, where modeling tools place mirror planes, and otherwise the three principal planes through the centroid; we refine the latter by reflective ICP~\cite{besl1992method}, pairing each sample with the surface point nearest its mirror image and refitting the bisecting plane. An input without a mirror plane is meshed as it is.

\mypara{Cross field.} We cut \mesh along $P$ and weld one half $M^+$ to its mirror image, giving every vertex, face, and corner a mirror twin $\tau(\cdot)$.
The field of $M^+$ is mirrored onto the image, $\mathbf{u}_{\tau(f)} = S\mathbf{u}_f$ and $\mathbf{v}_{\tau(f)} = -S\mathbf{v}_f$, with $S$ the linear part of the reflection; the second axis flips because a reflection reverses orientation.
Within $0.5h$ of $P$, we hold the field along $P$; otherwise, it could meet $P$ at any angle and place singularities on it (\cref{fig:supp_symmetry}).

\mypara{Parameterization.} We parameterize both halves jointly, tying the coordinates of every corner to those of its twin, $(u, v)_{\tau(c)} = (u_c, -v_c)$.
Across $P$, where the field runs along the plane, the transition between a face and its twin is a pure translation $\mathbf{t}$, so a corner $c$ on $P$ satisfies $(u_c, -v_c) = (u_c, v_c) + \mathbf{t}$.
QEx returns symmetric quads except inside folds, so we keep the quads of $M^+$ and replace the rest by their mirror images.

\section{Evaluation Details}
\label{sec:supp_eval_details}

\subsection{Data Preparation}
\label{sec:supp_eval_data}

\mypara{Source mesh selection and filtering.}
From each source asset, we manually pick the connected component that contains the face, and we discard assets with low-quality topology.
Nine of the 101 artist's meshes are stored as triangles; they have no quads to compare with and are left out of the \textbf{Loops} and \textbf{Edge dir.} metrics.

\mypara{Mesh standardization.}
The input given to every method is the artist's mesh triangulated, subdivided, and decimated~\cite{garland1997surface} to about 20k vertices, and scaled so that its largest dimension is 2.

\mypara{Target quad count.}
Every method targets the number of faces of the artist's mesh.
AutoRemesher does not hit its target exactly, so we rerun it with a rescaled target until its quad count is within 15\% of the artist's.

\subsection{Static Metrics}
\label{sec:supp_eval_static}

CrossLift~\cite{decatur2026look} crashes on one of the 101 meshes, so its metrics are averaged over the other 100.

\textbf{Loops}: we trace the closed edge loops of the artist's mesh and of the output.
An output loop follows an artist's loop at a point if it passes within one local artist quad size of it, on a surface facing the same way, and within $45^\circ$ of its direction.
An artist's loop is reproduced if a single closed output loop follows it over at least 80\% of its length.

\textbf{Edge dir.}: for each output edge, we take the closest point of the artist's mesh that faces the same way, and measure the angle, within the surface, between the edge and the nearer of the two edge directions of the artist's quad there.
This angle lies between $0^\circ$ and $45^\circ$, and randomly oriented edges would average $22.5^\circ$.
We average it over all output edges, weighting each edge by its squared length; edges that land on an artist's triangle are skipped.

\textbf{SJ}: at each of the four vertices of a quad, we take the sine of the angle between the two edges that meet there, negative if the corner is folded over with respect to the quad's normal.
The scaled Jacobian~\cite{knupp2001algebraic} of the quad is the smallest of these four values: 1 for a rectangle, 0 when two edges are parallel, and negative for an inverted quad.
We report the mean over all quads.

\textbf{CD}: the symmetric point-to-surface Chamfer distance~\cite{fan2017point} between the output and the input triangle mesh, with 20k samples on each.

\textbf{Time}: the running time of the meshing itself. For CrossLift and \ours, it excludes generating the VLM drawings and the cross field. %

\begin{figure*}[t]
    \centering
    \includegraphics[width=\textwidth]{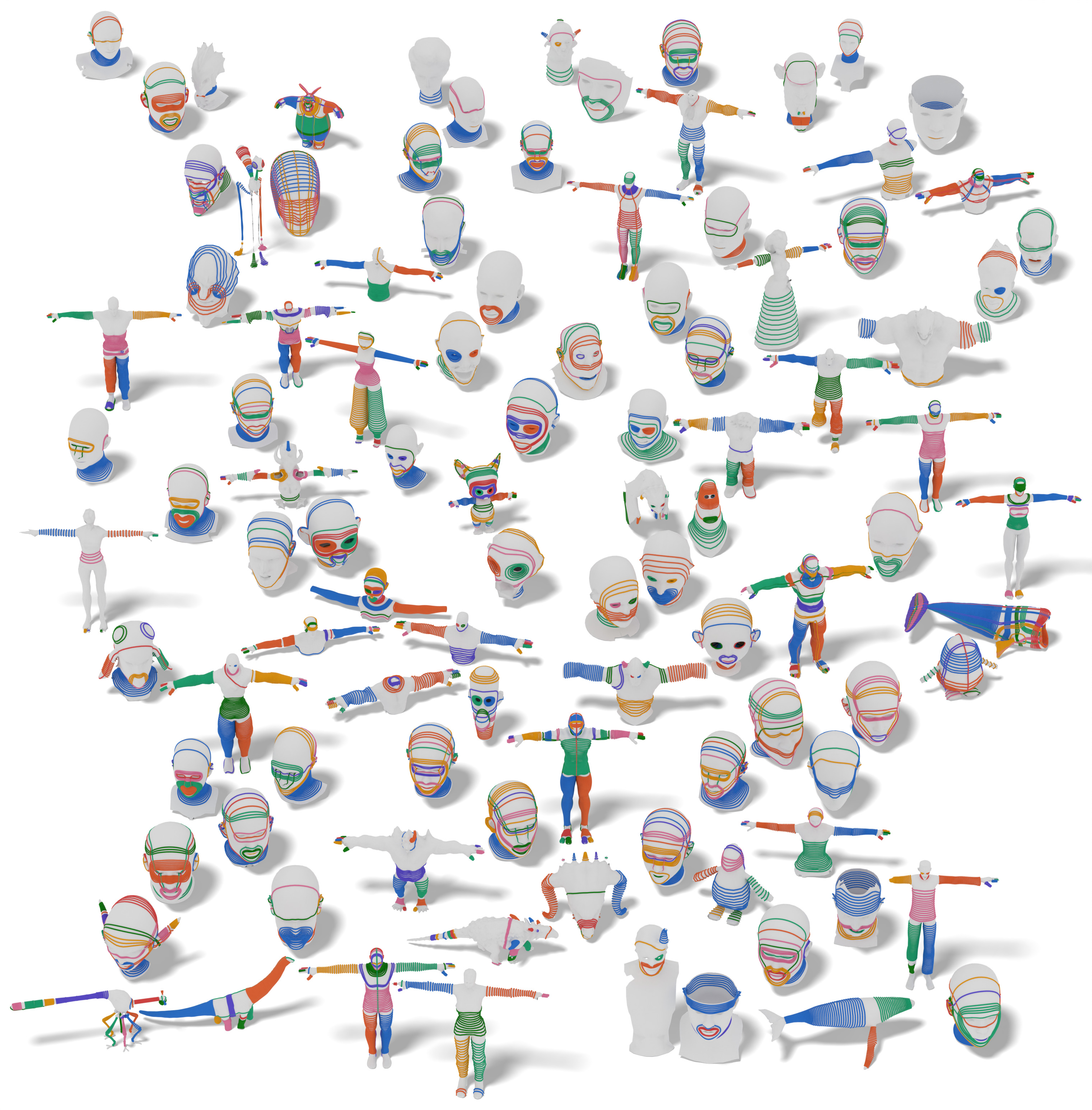}
    \vspace{-1.5em}
    \caption{The 101 meshes of our dataset remeshed by \ours (as in \cref{tab:main_results}), each family of parallel edge loops in a separate colour. The dataset spans 80 Mixamo~\cite{mixamo} and 18 Blender Studio~\cite{blenderstudio} characters and 3 Sketchfab~\cite{sketchfab} animals, from heads to full bodies. Per mesh, \ours closes a median of 42 edge loops in 12 families, close to the 47 of the artists' quad meshes and more than twice as many as AutoRemesher (18) and CrossLift (13).}
    \label{fig:supp_results_qualitative}
\end{figure*}

\begin{figure*}[t]
  \centering
  \includegraphics[width=\textwidth]{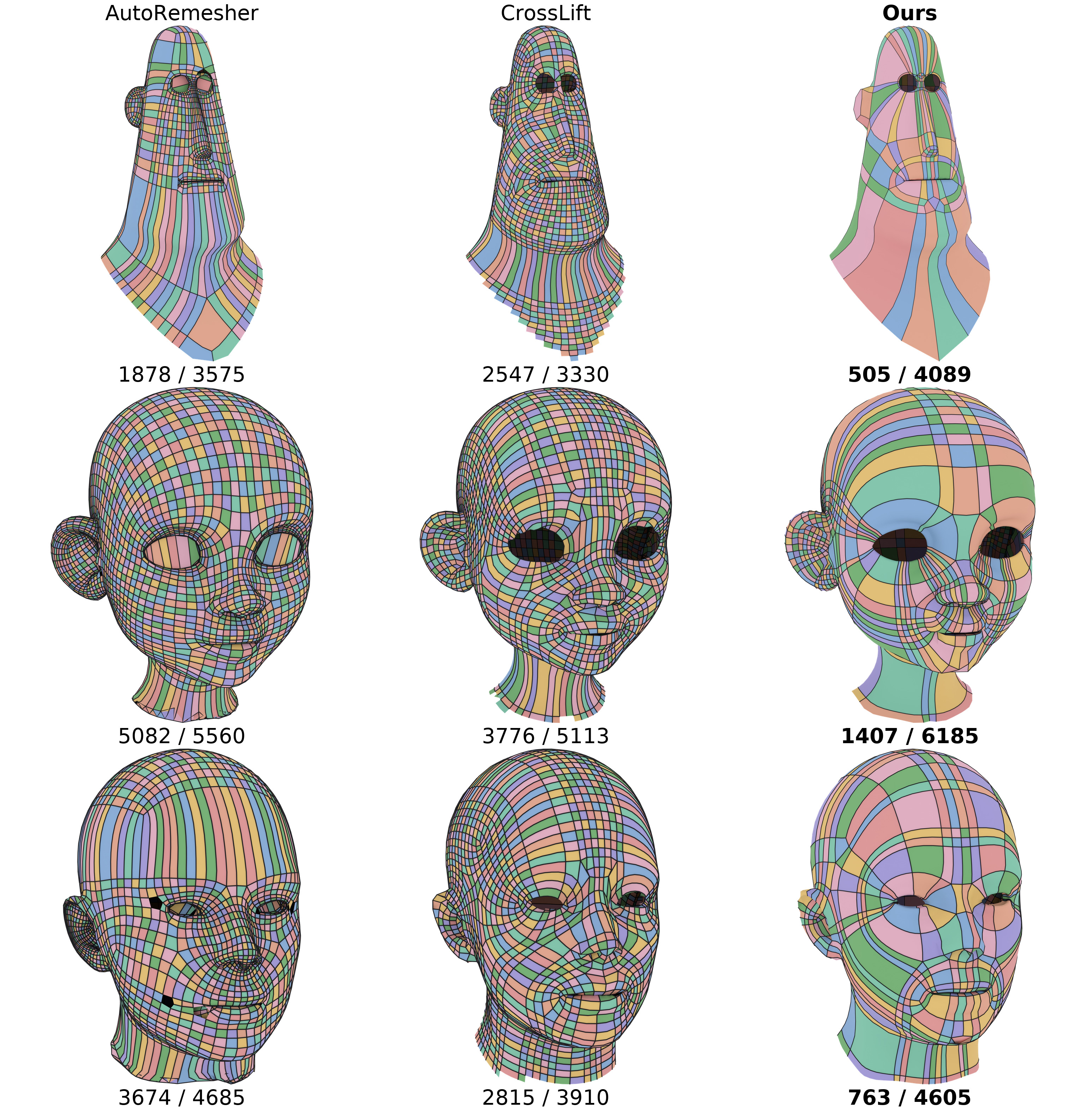}
  \caption{
      \textbf{Quad layouts.}
      The edge chains that start at irregular vertices (dark lines) cut each mesh into patches of regular quads (colours); number of patches / quads under each mesh.
      With closed edge loops, \ours's layout has a few large patches, while those of previous methods are split into thin strips: per quad, \ours has 3 to 6 times fewer patches on these meshes.
  }
  \label{fig:supp_quad_layout}
\end{figure*}

\subsection{Animation Metrics}
\label{sec:supp_eval_animation}

Of the 101 meshes in our dataset, only 10 had usable face rigs. Animation evaluation is therefore limited to only these 10 meshes.
We apply each rig control on its own and leave out controls that move the artist's mesh by less than 1\% of the head's height, which leaves 245 controls.
A rig is built for the artist's mesh, so we carry its motion over to each output: every output vertex is attached to the closest point of the artist's surface at rest whose normal agrees with its own, and moves with that point.
Both meshes are then subdivided twice using Catmull--Clark subdivision~\cite{catmull1978recursively}, as they would be for rendering.
For a control $t$, let $\alpha_t(\mathbf{p})$ be the angle between the normal of the output at a vertex and the normal of the artist's mesh at the point $\mathbf{p}$ it is attached to, $\alpha_0(\mathbf{p})$ the same angle at rest, and $\Omega_t$ the region that the control moves by at least 10\% of its largest displacement.
The normal error of the control is
\begin{equation}
  E_t = P_{95}\left(\alpha_t - \alpha_0;\, \Omega_t\right),
  \label{eq:normal-error}
\end{equation}
the area-weighted 95th percentile of the increase in this angle over $\Omega_t$.
Subtracting the angle at rest isolates the error caused by the deformation.
\textbf{Normal err.} is the median of $E_t$ over the 245 controls, and \textbf{Lowest} is the percentage of controls on which a method has the lowest $E_t$ of the three methods.

\section{Additional Results}
\label{sec:supp_extra_results}

\Cref{fig:supp_results_qualitative} shows the closed edge loops of \ours on all 101 meshes of our dataset.

\mypara{Quad layout.}
Closing edge loops also gives \ours a cleaner quad layout, although it never optimizes for one (\cref{fig:supp_quad_layout}).
Following every edge chain that leaves an irregular vertex until it reaches another irregular vertex or the boundary cuts a quad mesh into patches of regular quads; since a closed loop passes through no irregular vertex, closing loops keeps these chains short and the patches large.
On the 91 meshes where every method succeeds and the artist's mesh is mostly quads, \ours's layouts have a median of 354 patches per 1000 quads, against 765 for AutoRemesher, 863 for CrossLift, and 545 for the artist's meshes.

\end{document}